\ifdefined\pdfoutput\pdfoutput=1\fi
\documentclass[a4paper,11pt]{article}
\usepackage[T1]{fontenc}
\usepackage{lmodern}
\usepackage[left=20mm,right=20mm,top=20mm,bottom=22mm]{geometry}
\usepackage{amsmath,amssymb,amsthm,mathtools}
\usepackage{enumitem,booktabs,array,float}
\usepackage{fancyvrb}
\usepackage[hidelinks]{hyperref}
\setlist{itemsep=2pt,topsep=4pt}
\theoremstyle{definition}
\newtheorem{theorem}{Theorem}
\newtheorem{lemma}[theorem]{Lemma}

\DeclareMathOperator{\dist}{dist}
\DeclareMathOperator{\hop}{hop}
\DeclareMathOperator*{\argmin}{arg\,min}
\DefineVerbatimEnvironment{pseudocode}{Verbatim}{fontsize=\footnotesize,
  numbers=left,numbersep=6pt,baselinestretch=0.90,samepage=true,
  obeytabs=true,tabsize=4}

\title{Report-and-Run: A Simple Optimal Algorithm for All-Pairs Shortest Paths in Sparse Graphs}
\author{Ken-ichi Kawarabayashi\thanks{National Institute of Informatics \& The University of Tokyo, Tokyo, Japan, \texttt{k\_keniti@nii.ac.jp}. Supported by the Alexander von Humboldt Foundation (Humboldt Research Award), JSPS Kakenhi 26K21777 and JP25K24465, and by JST ASPIRE JPMJAP2302.}
	\and
	Yu Kohara\thanks{The University of Tokyo, Tokyo, Japan, \texttt{koharayu@is.s.u-tokyo.ac.jp}.}}
\date{December 2, 2026}

\begin{document}
\raggedbottom
\maketitle

\begin{abstract}
We present the \emph{Report-and-Run algorithm} (R\&R algorithm), a simple deterministic algorithm in the comparison--addition model that, given an $n$-vertex, $O(n)$-edge directed graph with arbitrary real edge weights, either detects a negative-weight cycle or solves the All-Pairs Shortest Paths (APSP) problem in $O(n^2)$ time. This matches the $\Omega(n^2)$ output-size lower bound and gives the first optimal algorithm for sparse APSP in the comparison--addition model.

We also introduce several variants of the R\&R algorithm. First, for directed graphs with non-negative real weights and constant maximum in-degree and out-degree, we study computing the $k$ nearest vertices from every source. Under constant-time allocation of uninitialized arrays, lazy initialization yields deterministic $O(nk)$ time and $O(n^2)$ space, whereas randomized hash tables give $O(nk)$ expected time and $O(nk)$ worst-case space. Second, we present blocking and edge-caching heuristics that substantially reduce both comparisons and additions compared with Dijkstra's algorithm on sparse random graphs. 
\end{abstract}

\clearpage

\section{Introduction}
Let $G = (V, E, w)$ be a directed graph with $n = |V|$ vertices, $m = |E|$ edges, and an edge-weight function $w : E \to \mathbb{R}$. If $G$ has no negative-weight cycle, the All-Pairs Shortest Paths (APSP) problem asks for the shortest-path distance for every ordered pair $(u, v) \in V^2$, with distance $\infty$ when $v$ is unreachable from $u$. Outputting all $|V^2| = n^2$ distances immediately gives an $\Omega(n^2)$ lower bound. We present the \emph{Report-and-Run algorithm} (R\&R algorithm), an optimal $\Theta(n^2)$-time algorithm for sparse graphs with $m = O(n)$ that either detects a negative-weight cycle or returns this distance matrix. 

\subsection{Related Work}
Classically, the Floyd--Warshall algorithm~\cite{floyd1962,warshall1962} solves APSP in $O(n^3)$ time. For non-negative real weights, running Dijkstra's algorithm~\cite{dijkstra} with Fibonacci heaps~\cite{fredman1987} from every vertex takes $O(mn + n^2 \log n)$ time, which Pettie~\cite{pettie2004} improved to $O(mn + n^2 \log \log n)$ in the comparison--addition model. In terms of comparison--addition complexity (counting only comparisons and additions, rather than total running time), Pettie~\cite{pettie2002} showed an $O(mn \log \alpha(m, n))$ upper bound for general directed graphs.\footnote{$\alpha$ denotes the inverse Ackermann function.}

In other models, Orlin and V\'egh~\cite{orlin-vegh} achieved $O(nm)$ time for non-negative integer weights in the word-RAM model. For undirected graphs, Pettie and Ramachandran~\cite{pettie-ramachandran2005} gave an $O(mn \log \alpha(m, n))$-time algorithm, which our algorithm also improves on sparse graphs. For dense graphs, the APSP hypothesis (conjecturing that no $O(n^{3 - \varepsilon})$-time algorithm exists for any fixed $\varepsilon > 0$ on directed graphs with polynomially bounded integer weights in the word-RAM model) was recently refuted by Alman and Vassilevska Williams~\cite{alman-williams2026}, who gave a deterministic $O(n^{2.9995})$-time algorithm (and refuted the real-weighted version via known reductions).

Closest in spirit to our approach is the work of Brodnik and Grgurovi\v{c}~\cite{brodnik-grgurovic} (following the idea of sharing shortest-path information across sources as in Karger et al.~\cite{karger1993}), which likewise maintains sorted settled lists per source, edge pointers, and round-by-round settlement (advancing all sources to the same settled-list size in each round). However, their algorithm resolves dependencies among candidates at the same list position via auxiliary single-source shortest path computations and does not achieve $O(n^2)$ time on general sparse graphs. Our key contribution is replacing those auxiliary computations with stack-based candidate propagation amortized against tentative distance updates, yielding deterministic $O(n^2)$ time on sparse graphs.

\textbf{Model of computation.}
Throughout this paper (unless otherwise noted in Section~\ref{sec:topk}), we work in the comparison--addition model: edge weights and tentative distances are exact real numbers manipulated only by comparison and addition, each in $O(1)$ time.\footnote{Reweighting in Section~\ref{sec:generalize} also uses subtraction, which can be replaced by addition via simple transposition.} Standard unit-cost operations are permitted on vertex identifiers, hop counts, array indices, and memory accesses. Running-time bounds count all elementary operations, not only real comparisons and additions. 

\begin{theorem}\label{thm:main}
In the comparison--addition model, there is a deterministic $O((n + m)^2)$-time algorithm that, given a real-weighted directed graph, detects a negative-weight cycle or solves APSP. In particular, for sparse graphs ($m = O(n)$), it runs in optimal $O(n^2)$ time.
\end{theorem}

\subsection{Intuition}
In standard Dijkstra's algorithm, each source maintains a priority queue to choose the next vertex to settle. In APSP, however, all sources can be processed in rounds and share settled-vertex information across vertices. The R\&R algorithm achieves this via vertex-ID notifications with stack-based candidate management (``Report'') and distance settlement with edge relaxation (``Run''), avoiding priority queues and running in $O(n^2)$ time on sparse graphs.

\section{The R\&R Algorithm}\label{sec:algorithm}
We first assume that the input directed graph has non-negative real weights and constant maximum in-degree and out-degree; Section~\ref{sec:generalize} removes these assumptions.

Assign the vertices distinct identifiers $0, \ldots, n - 1$, used as array indices and to break ties. For each source $s$ and vertex $v$ reachable from $s$, let $\dist(s, v)$ be the shortest-path distance from $s$ to $v$, and let $\hop(s, v)$ be the minimum number of edges among shortest $s$--$v$ paths. Define
\[
  \delta(s, v) = (\dist(s, v), \hop(s, v)), \qquad \kappa(s, v) = (\delta(s, v), v).
\]
Distance pairs and keys are compared lexicographically, using the fixed ordering of vertex identifiers. Addition of distance pairs is componentwise: $(d, \ell) + (d', \ell') \coloneq (d + d', \ell + \ell')$. Traversing an edge $e$ adds $(w(e), 1)$; since edge weights are non-negative, appending an edge strictly increases the distance pair lexicographically, even when $w(e) = 0$. For unreachable $v$, we set $\delta(s, v) = \kappa(s, v) = \infty$, where $\infty$ exceeds every finite distance pair or key, $(\infty, v) = \infty$, and $\infty + (w, 1) = \infty$ (with the distance coordinate of $D[s, v] = \infty$ taken to be $\infty$).

The algorithm maintains:
\begin{itemize}
  \item $D[s, v]$: tentative distance pair from $s$ to $v$.
  \item $\mathrm{settled}[s, v]$: boolean flag indicating whether $v$ is settled from $s$.
  \item $L[s]$: list of vertices settled from $s$, in increasing order of $\kappa(s, \cdot)$.
  \item $H[s]$: stack of candidate keys $(D[s, v], v)$.\footnote{Keys in $H[s]$ strictly decrease from bottom to top, so the top has the minimum key.}
  \item $\mathrm{ptr}[e]$: for edge $e = (s, u)$, the smallest unscanned index in $L[u]$.
\end{itemize}
Each entry in $H[s]$ stores its key at push time, with $H[s].\texttt{top()} = \infty$ for an empty stack. We use $0$-based indexing, and for a finite key $a = ((d, \ell), v)$, $a.\texttt{vertex}$ denotes $v$. The procedures \texttt{Settle} and \texttt{Offer} access the input graph and the arrays, lists, and stacks initialized by \texttt{R\&R} as shared state; $Q$ is passed by reference. 

First, settle each $s \in V$ from itself with $D[s, s] = (0, 0)$. Then repeat $n - 1$ times:
\begin{enumerate}
	\item Initialize a stack $Q$ with all vertices,\footnote{Extraction order from $Q$ is arbitrary.} and while $Q$ is nonempty, pop $u$ from $Q$ and process each incoming edge $e = (s, u)$ as follows: 
		\begin{enumerate}
			\item Find the first vertex $v$ in $L[u]$ unsettled from $s$.
			\item If found, call $\texttt{Offer}[Q](s, v)$.
			\item Otherwise, if $H[u]$ is nonempty, call $\texttt{Offer}[Q](s, H[u].\texttt{top().vertex})$.
		\end{enumerate}
		(In either case, \texttt{Offer} pushes $s$ onto $Q$ whenever it improves $H[s].\texttt{top()}$.)
	\item For each $s \in V$ with nonempty $H[s]$, settle $H[s].\texttt{top().vertex}$ (which minimizes the key among unsettled vertices).
\end{enumerate}

\subsection{Pseudocode}
\begin{pseudocode}
Settle(s, v): // Settle vertex v from s and pop already-settled entries from H[s]
	settled[s, v] = true
	L[s].append(v)
	for each edge e = (v, u):
		D[s, u] = min(D[s, u], D[s, v] + (w(e), 1))
	while H[s] is nonempty and settled[s, H[s].top().vertex]:
		H[s].pop()

Offer[Q](s, v): // Push (D[s, v], v) to H[s] and s to Q if it improves H[s].top()
	a = (D[s, v], v)
	if a < H[s].top():
		H[s].push(a)
		Q.push(s)

R&R(G):
	D = Matrix(n, n, infinity)
	settled = Matrix(n, n, false)
	L[s] = empty list for each s
	H[s] = empty stack for each s
	ptr[e] = 0 for each edge e

	for s in V:
		D[s, s] = (0, 0)
		Settle(s, s)

	for r = 1,...,n - 1:
		Q = Stack(V)
		while Q is nonempty: // Report candidate vertices
			u = Q.pop()
			for each incoming edge e = (s, u):
				while ptr[e] < |L[u]| and settled[s, L[u][ptr[e]]]:
					ptr[e] += 1

				if ptr[e] < |L[u]|:
					Offer[Q](s, L[u][ptr[e]])
				else if H[u] is nonempty:
					Offer[Q](s, H[u].top().vertex)

		for s in V: // Settle the next candidate from each source
			if H[s] is nonempty:
				Settle(s, H[s].top().vertex)

	return the distance coordinate of D
\end{pseudocode}

\section{Correctness}\label{sec:correctness}

In Lemmas~\ref{lem:propagation} and~\ref{lem:next}, assume that at the start of iteration $r$ ($1 \le r < n$), each $L[s]$ holds the first $r$ vertices reachable from $s$ in increasing order of $\kappa(s, \cdot)$ (or all of them if fewer than $r$), and that $D[s, v] = \delta(s, v)$ for every $v \in L[s]$. Let $S_s$ be the set of vertices in $L[s]$.

\begin{lemma}[Candidate Propagation]\label{lem:propagation}
For the \texttt{while} loop over $Q$ in iteration $r$:
\begin{enumerate}[label=(\roman*)]
	\item The loop terminates.
	\item Whenever $\texttt{Offer}(s, v)$ is called, $v \notin S_s$.
	\item Let $h_s$ be the top key of $H[s]$ at the end of the loop ($\infty$ if empty), and let $\bot \notin V$ indicate that no candidate vertex is available. For each edge $e = (s, u)$, define 
		\[
			z_e =
			\begin{cases}
				\displaystyle\argmin_{v \in S_u \setminus S_s} \kappa(u, v),
					& S_u \setminus S_s \ne \emptyset,\\[6pt]
				H[u].\texttt{top().vertex},
					& S_u \setminus S_s = \emptyset,\ h_u \ne \infty,\\
				\bot, & \text{otherwise}.
			\end{cases}
		\]
		If $z_e \ne \bot$, then $h_s \le \bigl(D[s, z_e], z_e\bigr)$.
\end{enumerate}
\end{lemma}

\begin{proof}
During the loop, $D$ and $L$ are unchanged, and for each $s$, the keys pushed onto $H[s]$ strictly decrease. Since only finitely many keys can be pushed per $s$, $Q$ receives finitely many pushes, proving~(i).

At the start of iteration $r$, \texttt{Settle} guarantees that the top vertex of any nonempty $H[s]$ is not in $S_s$. We show this invariant is preserved, which gives~(ii). Fix an edge $e = (s, u)$. In the \texttt{if ptr[e] < |L[u]|} branch, the offered vertex is outside $S_s$ by definition, preserving the invariant. Otherwise, $S_u \subseteq S_s$. If $H[u]$ has a top vertex $v$, then $v$ is reachable from $u$ and unsettled, so $|S_u| = r \ge |S_s|$ by our assumption on $L$, giving $S_u = S_s$. Hence $v \notin S_s$, preserving the invariant and proving~(ii).

Every vertex enters $Q$ initially, and $u$ is pushed onto $Q$ whenever $H[u].\texttt{top()}$ changes. Thus every edge $e = (s, u)$ is processed after $H[u].\texttt{top()}$ reaches its final value. If $z_e \ne \bot$, $\texttt{Offer}(s, z_e)$ is called then; since $H[s].\texttt{top()}$ never increases, (iii) follows.
\end{proof}

\begin{lemma}[Next Vertex to Settle]\label{lem:next}
In Lemma~\ref{lem:propagation}(iii), $h_s = \kappa_s^* \coloneq \min_{v \notin S_s} \kappa(s, v)$.\footnote{We take $\min \emptyset = \infty$.}
\end{lemma}

\begin{proof}
By relaxation and Lemma~\ref{lem:propagation}(ii), $h_u \ge \min_{x \notin S_u} \kappa(u, x)$ for all $u$. If no unsettled vertex is reachable from $s$, then $h_s = \kappa_s^* = \infty$.

Otherwise, let $v$ minimize $\kappa(s, v)$ among reachable vertices outside $S_s$, and let $P = (p_0, p_1, \ldots, p_\ell)$ be a shortest path\footnote{Minimizing the distance pair $\delta$, including hops.} from $p_0 = s$ to $p_\ell = v$. For any $i$ and any $x \notin S_s$, if $\kappa(p_i, x) < \kappa(p_i, v)$, then by componentwise addition and the shared vertex-ID tie-break,
\[
	\kappa(s, x) \le \bigl(\delta(s, p_i) + \delta(p_i, x),\, x\bigr) < \bigl(\delta(s, p_i) + \delta(p_i, v),\, v\bigr) = \kappa(s, v),
\]
contradicting the minimality of $v$. Hence $v = \argmin_{x \notin S_s} \kappa(p_i, x)$ for every $i$. In particular, if $v \notin S_{p_i}$, every $x \in S_{p_i}$ satisfies $\kappa(p_i, x) < \kappa(p_i, v)$ and thus lies in $S_s$, giving $S_{p_i} \subseteq S_s$; since $v$ is reachable and unsettled from both $s$ and $p_i$, we have $|S_{p_i}| = |S_s| = r$, so $S_{p_i} = S_s$.

We prove by induction on $i = \ell, \ldots, 0$ that $v \in S_{p_i}$ or $h_{p_i} = \kappa(p_i, v)$. The base case $i = \ell$ holds since $v \in S_v$. If $v \notin S_{p_i}$, then $S_{p_i} = S_s$. For $e = (p_i, p_{i+1})$, whether $v \in S_{p_{i+1}}$ (by minimality of $\kappa(p_{i+1}, v)$) or $v \notin S_{p_{i+1}}$ (by $S_{p_{i+1}} = S_s$ and the induction hypothesis), Lemma~\ref{lem:propagation}(iii) gives $z_e = v$. Since $v$ is the next vertex to settle from $p_i$, $D[p_i, v] = \delta(p_i, v)$ as in Dijkstra's algorithm. Hence
\[
	\kappa(p_i, v) \le h_{p_i} \le \bigl(D[p_i, v], v\bigr) = \kappa(p_i, v).
\]
Setting $i = 0$ yields $h_s = \kappa(s, v) = \kappa_s^*$.
\end{proof}

\begin{lemma}[Order of Settled Vertices]\label{lem:order}
After $r - 1$ iterations ($1 \le r \le n$),\footnote{For $r = 1$, right after each source settles itself.} each $L[s]$ holds the first $r$ vertices reachable from $s$ in increasing order of $\kappa(s, \cdot)$ (or all of them if fewer than $r$), and $D[s, v] = \delta(s, v)$ for every $v \in L[s]$.
\end{lemma}

\begin{proof}
We use induction on $r$. For $r = 1$, $L[s] = [s]$ and $D[s, s] = (0, 0) = \delta(s, s)$. Assuming the claim holds at the start of iteration $r$, the \texttt{while} loop terminates by Lemma~\ref{lem:propagation}(i), and $H[s].\texttt{top()}$ holds the minimum unsettled key $\kappa_s^*$ by Lemma~\ref{lem:next}. If $H[s]$ is nonempty with top vertex $v$, then $\kappa(s, v) \le (D[s, v], v) \le h_s = \kappa(s, v)$, so $D[s, v] = \delta(s, v)$ when \texttt{Settle} appends $v$ to $L[s]$; otherwise $L[s]$ is unchanged.
\end{proof}

Setting $r = n$ in Lemma~\ref{lem:order} proves the correctness of \texttt{R\&R} for APSP.

\section{Complexity}\label{sec:complexity}

\begin{lemma}\label{lem:work}
Assume constant maximum in-degree and out-degree. For any integer $1 \le k \le n$, settling each source from itself and running the first $k - 1$ iterations takes $O(nk)$ time, excluding the initialization of $D$ and $\mathrm{settled}$. During this execution, each source modifies $O(k)$ entries of $D$ and $\mathrm{settled}$, and the auxiliary space outside $D$ and $\mathrm{settled}$ is $O(nk)$.
\end{lemma}

\begin{proof}
Across all sources, \texttt{Settle} is called $O(nk)$ times, and by constant out-degree each call updates $O(1)$ entries of $D$. Once $(D[s, v], v)$ is pushed onto $H[s]$ by \texttt{Offer}, it is never pushed again unless $D[s, v]$ changes; hence the stacks $H[s]$ receive $O(nk)$ pushes and pops in total.

The total number of pushes onto $Q$ equals the pushes onto $H$ plus $n$ initial pushes per iteration, which is $O(nk)$. Each $\mathrm{ptr}[e]$ advances at most $k$ times; since vertices have constant in-degree, the \texttt{while} loops over $Q$ take $O(nk + mk) = O(nk)$ time.

Each source performs $O(k)$ distance updates and settlements, modifying $O(k)$ entries in its rows of $D$ and $\mathrm{settled}$. Total insertions into $L$, $H$, and $Q$ are $O(nk)$, and all other structures use $O(n + m) = O(n)$ space, giving $O(nk)$ auxiliary space.
\end{proof}

Setting $k = n$, \texttt{R\&R} runs in $O(n^2)$ time and space, including matrix initialization and output.

\subsection{General Degrees and Negative Weights}\label{sec:generalize}
Johnson's reweighting~\cite{johnson} first reduces negative weights to the non-negative case via Bellman--Ford~\cite{bellman1958}, detecting any negative cycle or computing vertex potentials in $O(n + nm)$ time. A known degree-reduction transformation~\cite[Section~2]{duan2025} then converts the reweighted graph in $O(n + m)$ time into an equivalent constant-degree graph with $N = O(n + m)$ vertices and edges, preserving all distances. Running \texttt{R\&R} on this graph takes $O(N^2) = O((n + m)^2)$ time, and recovering the original distances from the potentials takes $O(n^2)$ time; since $O(n + nm)$ and $O(n^2)$ are both within $O((n + m)^2)$, Theorem~\ref{thm:main} follows.

\section{Variants of the R\&R Algorithm}\label{sec:variants}

\subsection{Finding the \texorpdfstring{$k$}{k} Nearest Vertices}\label{sec:topk}
For a directed graph $G$ with non-negative real weights and constant maximum in-degree and out-degree,\footnote{Auxiliary vertices introduced by degree reduction may appear among the $k$ nearest, displacing original vertices.} fix an integer $1 \le k \le n$. For each source $s$, we seek the first $k$ vertices reachable from $s$ in increasing order of $\kappa(s, \cdot)$ (including $s$), or all reachable vertices if fewer than $k$ exist, together with their shortest-path distances. We give three implementations with the time and space guarantees stated below. 

We truncate \texttt{R\&R} after iterations $r = 1, \ldots, k - 1$ and return each $L[s]$ together with the corresponding distances. By Lemma~\ref{lem:order}, this yields the exact $k$ nearest vertices, and by Lemma~\ref{lem:work}, the running time excluding matrix initialization is $O(nk)$. It remains to avoid the $O(n^2)$ initialization cost of $D$ and $\mathrm{settled}$.

To this end, we replace each row of $D$ and $\mathrm{settled}$ with a dictionary that returns $\infty$ and $\mathrm{false}$, respectively, for absent keys without inserting them on lookup. By Lemma~\ref{lem:work}, each dictionary stores at most $O(k)$ entries. Thus we need a dictionary supporting $O(nk)$ total initialization and $O(1)$ lookup and update:
\begin{itemize}
	\item \textbf{$O(1)$-time memory allocation and $O(n^2)$ space:}
	Implement $D$ and $\mathrm{settled}$ with sparse sets~\cite{briggs-torczon}. Assuming uninitialized memory can be allocated in $O(1)$ time, this runs in deterministic $O(nk)$ time and $O(n^2)$ space.

	\item \textbf{Word-RAM model with $k = (\log n)^{O(1)}$:}
	Using word-RAM operations (with word length $\Theta(\log n)$) on vertex identifiers, indices, and dictionary keys,\footnote{Edge weights and distances are stored in exact real registers supporting $O(1)$-time comparison and addition.} implement $D$ and $\mathrm{settled}$ via the dynamic integer dictionary of P\v{a}tra\c{s}cu and Thorup~\cite{patrascu-thorup}. Each dictionary uses $O(k)$ space with deterministic $O(1)$ lookup and update, giving deterministic $O(nk)$ time and $O(nk)$ space.

	\item \textbf{Randomized hashing:}
	Implement $D$ and $\mathrm{settled}$ with hash tables supporting $O(1)$ expected lookup and update, yielding $O(nk)$ expected time and $O(nk)$ worst-case space.
\end{itemize}

\subsection{Heuristics}\label{sec:heuristics}
For a directed graph with non-negative real weights (e.g., after the preprocessing of Section~\ref{sec:generalize}), we describe two heuristics, blocking and edge caching, motivated by improving cache locality and reducing the numbers of comparisons and additions involving distances on sparse graphs.

\subsubsection{Blocking}\label{sec:blocking}
In the basic R\&R algorithm, each iteration settles only one vertex per source, causing frequent switches between sources, poor cache locality, and significant overhead in the ``Report'' phase. We introduce a block size $B \in \mathbb{Z}_{\ge 1}$: from a state where every unfinished\footnote{A source $s$ is \emph{finished} once every vertex reachable from $s$ has been settled (equivalently, $\kappa_s^* = \infty$).} source $s$ satisfies $|L[s]| = r$, we process each unfinished source until $|L[s]| = \min\{r + B, n\}$ or $s$ is finished, in two phases: 
\begin{enumerate}
	\item \textbf{Run Phase:} For each source $s$, settle up to $B$ vertices consecutively whenever the next vertex can be certified locally without waiting for other sources.
	\item \textbf{Report Phase:} Advance the remaining unfinished sources with $|L[s]| < \min\{r + B, n\}$ one vertex at a time in increasing order of $|L[s]|$.
\end{enumerate}

\textbf{Recurrence for the next key.}
Assume that each $L[s]$ consists of the first $|L[s]|$ vertices reachable from $s$ in increasing order of $\kappa(s, \cdot)$, and let $S_s$ be the set of vertices in $L[s]$. Extending addition to keys by $((d, \ell), v) + (w(e), 1) \coloneq ((d + w(e), \ell + 1), v)$ with $\infty + (w(e), 1) = \infty$, the next key to settle from $s$, $\kappa_s^* \coloneq \min_{v \notin S_s} \kappa(s, v)$, satisfies
\begin{equation}\label{eq:blocking-rec}
	\kappa_s^* = \min_{e = (s, u) \in E} c(e), \qquad
	c(e) \coloneq \min_{v \notin S_s} \kappa(u, v) + (w(e), 1).
\end{equation}

\textbf{Run Phase.}
For each outgoing edge $e = (s, u)$, advance $\mathrm{ptr}[e]$ to the first vertex $v \in L[u] \setminus S_s$. The edge contribution $c(e)$ falls into three cases:
\begin{itemize}
	\item \textbf{Found:} Such a vertex $v$ exists; since $L[u]$ is sorted by $\kappa(u, \cdot)$, $c(e) = \kappa(u, v) + (w(e), 1)$.
	\item \textbf{Done:} No such $v$ exists and $u$ is finished; then $c(e) = \infty$.
	\item \textbf{NotFound:} No such $v$ exists and $u$ is unfinished; then $S_u \subseteq S_s$, and every $v \notin S_s$ satisfies $\kappa(u, v) > \kappa(u, L[u].\texttt{back()})$ (where $L[u].\texttt{back()}$ is the last vertex of $L[u]$), so $c(e) > \kappa(u, L[u].\texttt{back()}) + (w(e), 1)$.
\end{itemize}
Whenever the minimum $c(e)$ over \textbf{Found} and \textbf{Done} edges is at most every \textbf{NotFound} lower bound, that minimum equals $\kappa_s^*$. If this minimum key is finite, we settle its vertex component immediately and repeat for the same source $s$; if it is $\infty$, we mark $s$ finished.

\textbf{Report Phase.}
For unfinished sources remaining at $|L[s]| < \min\{r + B, n\}$, we iterate $j = r, \ldots, \min\{r + B, n\} - 1$ in increasing order and simultaneously advance all unfinished sources with $|L[s]| = j$ by one vertex.

At the start of step $j$, every unfinished source $u$ satisfies $|L[u]| \ge j$. If an outgoing edge $e = (s, u)$ from a source $s$ with $|L[s]| = j$ is \textbf{NotFound} ($S_u \subseteq S_s$ and $u$ is unfinished), then $|S_u| \ge j = |S_s|$ forces $S_u = S_s$ and $|L[u]| = j$; hence $u$ also participates in step $j$ (if $|L[u]| > j$, then $L[u] \setminus S_s \ne \emptyset$, so $e$ is \textbf{Found}). Therefore $c(e) = \kappa_u^* + (w(e), 1)$, and step $j$ is self-contained among its participating sources.

Let $b_s$ be the minimum of $c(e)$ over \textbf{Found} and \textbf{Done} edges of $s$, and let $E'$ be the set of \textbf{NotFound} edges leaving participating sources. Each participating source $s$ satisfies 
\[
	\kappa_s^* = \min\left\{b_s,\ \min_{e = (s, u) \in E'} \bigl(\kappa_u^* + (w(e), 1)\bigr)\right\}.
\]
We initialize each participating source's candidate key to $q_s = b_s$, push those with finite $q_s$ onto a stack worklist (using Boolean flags to avoid duplicates), and propagate improvements $q_u + (w(e), 1) < q_s$ backward along $E'$. Every $q_s$ remains at least $\kappa_s^*$. Conversely, for any finite $\kappa_s^*$, following minimizing edges in $E'$ strictly decreases the distance pair and must reach some $u$ with $b_u = \kappa_u^*$ in finitely many steps. Thus propagation terminates with exact $\kappa_s^*$ for every participating source. For each participating source $s$, we settle the vertex of $\kappa_s^*$ if $\kappa_s^* < \infty$, and mark $s$ finished if $\kappa_s^* = \infty$; at the end of the block, every unfinished source again satisfies $|L[s]| = \min\{r + B, n\}$.

Blocking is used here as a practical heuristic rather than a worst-case $O(n^2)$ algorithm.

\subsubsection{Edge Caching}\label{sec:edge-caching}
Because the blocking recurrence~\eqref{eq:blocking-rec} computes $\kappa_s^*$ directly from $L[u]$, there is no need to explicitly maintain $D$ or $H$. Instead, each $L[s]$ stores both the settled vertex IDs and their keys, and each edge $e$ caches a single candidate value. Specifically, for each edge $e = (s, u)$, once $\mathrm{ptr}[e]$ finds the first unsettled vertex $v \in L[u] \setminus S_s$, we compute $\kappa(u, v) + (w(e), 1)$ once and cache it on $e$. This cached value remains valid until $v$ is settled from $s$, at which point it is recomputed.

In this way, edge relaxation in \texttt{Settle} is eliminated, and edge-weight additions occur only for computing cached candidates, evaluating \textbf{NotFound} lower bounds, and propagating keys in the Report Phase, reducing the number of edges updated per vertex settlement.

\section{Comparison and Addition Counts}\label{sec:evaluation}
To evaluate the R\&R algorithm independently of hardware and show that it already uses fewer real comparisons and additions than Dijkstra's algorithm at moderate graph sizes, this section quantitatively compares these operation counts for both algorithms.\footnote{Our benchmark code is available at \url{https://github.com/Vi24E/Report-and-Run}.}

We test on random simple directed graphs $G(n, m)$ with $n$ vertices and average out-degree $\rho$ ($m = \rho n$ edges), obtained by sampling $m$ distinct ordered pairs uniformly without replacement from all $n(n - 1)$ non-loop arcs. Each edge weight is drawn independently and uniformly from $\{1, 2, \ldots, 10^9\}$ and divided by $2^{20}$. For each $(n, \rho)$, we run 16 trials with distinct random seeds and average the operation counts.

We count only primitive comparisons between finite real distances and additions of a distance and an edge weight, excluding all other operations. We compare Dijkstra's algorithm using indexed 2-ary, 4-ary, and Fibonacci heaps against basic R\&R and Blocked R\&R ($B = 32$, combining both blocking and edge caching).\footnote{In our benchmark implementations, Dijkstra's algorithm and basic R\&R include minor optimizations such as skipping edge relaxations to already-settled vertices.} Tables~\ref{tab:ops-cmp} and~\ref{tab:ops-add}\footnote{In Table~\ref{tab:ops-add}, the three Dijkstra implementations share a column because rare equal-distance tie-breaking causes only minor differences that do not affect the displayed values.} report the average comparison and addition counts normalized by $n^2$ for $n \in \{1024, 2048, 4096\}$ and $\rho \in \{1.5, 2, 4, 8\}$. 

Both Dijkstra's algorithm and R\&R exhibit comparison counts consistent with their theoretical bounds. Moreover, blocking and edge caching prove to be effective heuristics on these random graphs: across all tested $(n, \rho)$, the blocked implementation uses fewer finite-real comparisons and additions\footnote{For $\rho = 1.5$ and $n \in \{1024, 2048\}$, the unrounded averages are strictly smaller ($0.3555 < 0.3559$ and $0.3603 < 0.3648$), though both round to $0.36$ in Table~\ref{tab:ops-add}.} than all three Dijkstra implementations (even at $n = 1024, \rho = 8$, where basic R\&R uses more finite-real comparisons than Fibonacci-heap Dijkstra). In particular, the sharp reduction in additions at $\rho \ge 2$ is a direct result of edge caching.

\begin{table}[H]
\centering
\caption{Average finite real comparisons, normalized by $n^2$, on random directed graphs $G(n, \rho n)$ (16 trials; ``Fib'' denotes a Fibonacci heap, and ``Blocked'' denotes R\&R with blocking $B = 32$ and edge caching).}\label{tab:ops-cmp}
\begin{tabular}{rrccccc}
\toprule
$n$ & $\rho$ & Dijkstra (2-ary) & Dijkstra (4-ary) & Dijkstra (Fib) & R\&R & Blocked ($B=32$) \\
\midrule
1024 & 1.5 &  3.34 &  3.69 &  2.46 &  0.31 &  0.27 \\
     & 2   &  7.95 &  8.67 &  5.89 &  1.24 &  1.07 \\
     & 4   & 16.18 & 16.87 & 12.23 &  6.55 &  4.89 \\
     & 8   & 20.70 & 21.22 & 16.22 & 17.60 & 12.67 \\
\midrule
2048 & 1.5 &  4.10 &  4.50 &  3.03 &  0.32 &  0.28 \\
     & 2   &  9.21 &  9.85 &  6.85 &  1.22 &  1.01 \\
     & 4   & 18.08 & 18.93 & 13.66 &  6.55 &  4.90 \\
     & 8   & 22.72 & 23.07 & 17.72 & 17.55 & 12.47 \\
\midrule
4096 & 1.5 &  4.64 &  5.05 &  3.45 &  0.30 &  0.26 \\
     & 2   & 10.57 & 11.35 &  7.88 &  1.23 &  1.01 \\
     & 4   & 19.98 & 20.67 & 15.07 &  6.52 &  4.84 \\
     & 8   & 24.75 & 25.25 & 19.25 & 17.56 & 12.40 \\
\bottomrule
\end{tabular}
\end{table}

\begin{table}[H]
\centering
\caption{Average real additions, normalized by $n^2$, on random directed graphs $G(n, \rho n)$ (16 trials). All three Dijkstra implementations agree to the displayed precision.}\label{tab:ops-add}
\begin{tabular}{rrccc}
\toprule
$n$ & $\rho$ & Dijkstra (2-ary / 4-ary / Fib) & R\&R & Blocked ($B=32$) \\
\midrule
1024 & 1.5 & 0.36 & 0.36 & 0.36 \\
     & 2   & 0.75 & 0.75 & 0.70 \\
     & 4   & 1.97 & 1.97 & 1.05 \\
     & 8   & 3.99 & 3.99 & 1.26 \\
\midrule
2048 & 1.5 & 0.36 & 0.36 & 0.36 \\
     & 2   & 0.76 & 0.76 & 0.65 \\
     & 4   & 1.97 & 1.97 & 1.03 \\
     & 8   & 3.99 & 3.99 & 1.12 \\
\midrule
4096 & 1.5 & 0.36 & 0.36 & 0.35 \\
     & 2   & 0.77 & 0.77 & 0.65 \\
     & 4   & 1.96 & 1.96 & 0.99 \\
     & 8   & 4.00 & 4.00 & 1.06 \\
\bottomrule
\end{tabular}
\end{table}

\section{AI Disclosure}
This research was conducted in collaboration with OpenAI's GPT Astra. The manuscript was written primarily by the authors, with editorial assistance from Google's Gemini Neon. The code used in the experiments was generated by OpenAI's GPT Astra.

\end{document}